\documentclass[%
notitlepage,
twocolumn,
superscriptaddress,
nobibnotes,
 amsmath,amssymb,
 aps,
noeprint
]{revtex4-2}

\usepackage{graphicx}
\usepackage{dcolumn}
\usepackage{bm}
\usepackage[normalem]{ulem}
\usepackage{subcaption}
\usepackage{cancel}
\usepackage{comment}
\usepackage{hyperref}
\usepackage{cleveref}
\crefname{figure}{Fig.}{Figs.}
\crefname{equation}{Eq.}{Eqs.}
\crefname{section}{Sec.}{Secs.}
\crefname{appendix}{App.}{Apps.}
\crefname{table}{Tab.}{Tabs.}
\usepackage{amsmath, amsfonts, amsthm, mathtools, amssymb, amsbsy} 
\usepackage{xcolor}
\usepackage{placeins}

\begin{document}

\preprint{APS/123-QED}

\title{Theory of Excitonic Exceptional Points Under Tilted Magnetic Fields in MoSe$_2$ Monolayers}

\author{Michiel Snoeken}
\email{m.snoeken@tu-berlin.de}
\author{Leonard Schneider}
\author{Andreas Knorr}
\affiliation{Nichtlineare Optik und Quantenelektronik, Institut für Physik und Astronomie (IFPA), Technische Universität Berlin, 10623 Berlin, Germany}

\author{Henry Mittenzwey}
\affiliation{Institut für Theoretische Physik und Zentrum für Materialforschung, Justus-Liebig-Universität Gießen, 35392 Gießen, Germany}

\date{\today}

\begin{abstract}
We propose a method to realize an exceptional point for the energetically lowest-lying spin-bright and spin-dark excitons in MoSe$_2$ monolayers by utilizing strong and tilted magnetic fields. The out-of-plane component of the magnetic field can be used to force energetic degeneracy upon the spin-bright and spin-dark exciton, separated by merely 1.5 meV for MoSe$_2$, whereas the in-plane component of the magnetic field couples both excitonic states. Having established degeneracy, an exceptional point can be found on the boundary of the weak coupling and strong coupling regime. Moreover, we demonstrate how signatures of the exceptional point can be detected explicitly in the linear absorption spectrum.
\end{abstract}

\maketitle

\textit{Introduction}–––Transition-metal dichalcogenide (TMDC) monolayers are atomically thin semiconductors in which strongly bound excitons can be studied with astonishing precision \cite{wang2018colloquium}. Among the various species of TMDC materials, MoSe$_2$ holds a distinguished position, because 
the energetic separation between the spin-bright and spin-dark exciton, the dark-bright splitting, is merely 1.5\,meV \cite {Robert_2020,Lu_2020}. The spin-bright and spin-dark excitons in TMDC monolayers have ultrashort coherence lifetimes on (sub)-picosecond scales due to their interactive nature with environmental degrees of freedom such as photons or phonons \cite{moody2015intrinsic,Selig_2016,lengers2020theory}. Decay to an environment generally renders the system effectively non-Hermitian –– this can refer to the Hamiltonian itself \cite{rotter2009non} or the resulting equations of motion \cite{kwong2024gapless} ––  if the environmental degrees of freedom are neglected in e.g.\ bath approximations \cite{breuer2002theory}. Non-Hermitian Hamiltonians no longer guarantee real eigenvalues, nor orthogonal eigenstates. This can lead to the manifestation of points in parameter space where eigenvalues and eigenstates coalesce and the Hamiltonian becomes undiagonalizable, so-called exceptional points. In photonics, exceptional points have already been successfully identified and proposed for various applications \cite{xiao2025non} like unidirectional light \cite{regensburger2012parity,yin2013unidirectional,PhysRevA.82.043803}, enhanced sensing \cite{hodaei2017enhanced}, optical funneling \cite{weidemann2020topological} and single-mode lasing \cite{feng2014single,hodaei2014parity}. In other fields like optomechanics \cite{ren2017ultrasensitive} and acoustics \cite{zhu2014pt}, exceptional points have also been widely investigated. Even in dissipative qubits, the existence of exceptional points has been confirmed but is still a topic of debate \cite{naghiloo2019quantum,chen2022decoherence,wu2019observation,ding2021experimental}. 
In bulk semiconductors such as EuO, an exceptional point between incoherent bright and dark excitons tunable by temperature was recently observed \cite{li2026discovery}. 
In thin semiconductors, to date, the possible manifestation of exceptional points for excitons requires momentum-dependent intervalley exchange coupling 
\cite{wang2024non,perfetto2025exceptionalexcitons,zhang2026non} or
strong light--matter coupling using exciton-polaritons \cite{wurdack2023negative,bleu2024dissipative,binder2024non}.

\begin{figure}[h]
    \centering
    \includegraphics[width=1\linewidth]{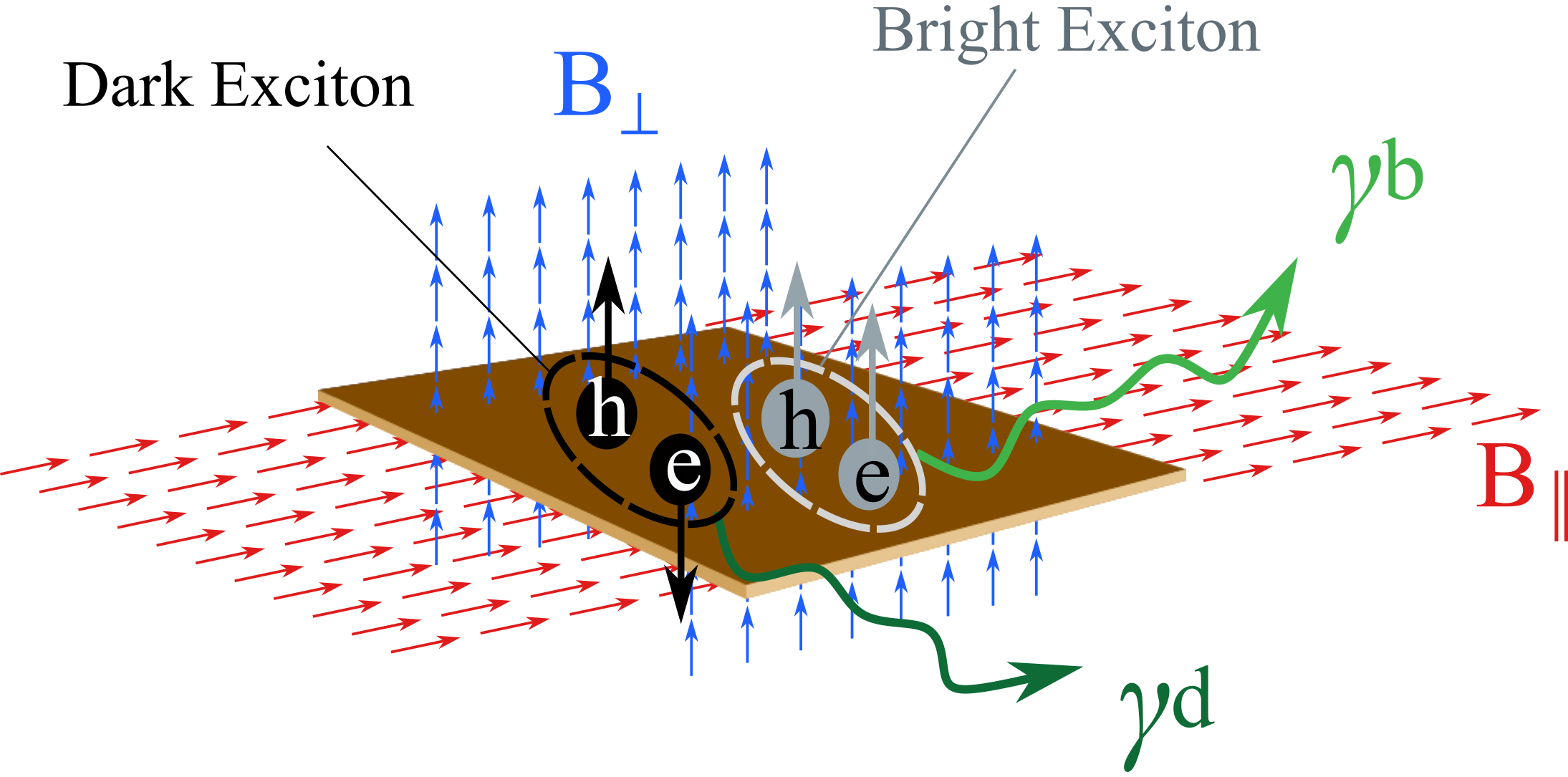}
    \caption{Spin-bright exciton (grey) with decay $\gamma^b$ (light green) and spin-dark exciton (black) with decay $\gamma^d$ (dark green) in a MoSe$_2$ monolayer (brown) under the influence of a homogeneous in-plane magnetic field $B_\parallel$ (red) and a homogeneous out-of-plane magnetic field $B_\perp$ (blue). }
    \label{fig: sketch}
\end{figure}

Within this work, we propose to utilize the energetically lowest-lying spin-bright and spin-dark exciton in MoSe$_2$ to find an exceptional point by using tilted magnetic fields, cf. \cref{fig: sketch}, at zero center-of-mass momentum opening up the possibility for its direct optical experimental detection. Because of the small dark-bright splitting, the spin-bright and spin-dark excitons can be easily tuned into degeneracy due to their different g-factors \cite{Robert_2020,faria2022first} via the out-of-plane component \cite{Robert_2020, Lu_2020}. Upon considering distinct coherence decay rates and additionally tuning the in-plane magnetic field, we uncover an exceptional point at the crossover from the weak to the strong coupling regime, mimicking a passive $\mathcal{PT}$-symmetric gain--loss system \cite{bender2024PT,wang2024non,alase2022operational,mostafazadeh2010pseudo,mostafazadeh2003exact,bender1998real}. 
At the exceptional point, the lineshape of the linear absorption acquires a squared-Lorentzian contribution known from photonic systems \cite{ren2021quasinormal,khanbekyan2020decay,hashemi2022linear,pick2017general}.

The manuscript is structured as follows: First, we construct an effective and non-Hermitian Hamiltonian from a microscopic framework, then, we demonstrate the existence of an exceptional point by tuning the tilted magnetic field appropriately, and, at last, we discuss signatures of such an exceptional point in absorption spectra and its possible experimental detection.

\textit{Theory}–––By using the unit-operator method \cite{https://doi.org/10.1002/pssb.201800185,ivanov1993self} for undoped semiconductors that projects the full Hilbert space onto an electron--hole pair space, we construct the excitonic Hamiltonian $\hat H$ as follows:
\begin{equation}
\label{eq: Hamiltonian}
\hat H = \hat H_{\text{X-0}} + \hat{H}_{\text{X-light}} + \hat{H}_{B_{\parallel}} + \hat{H}_{B_{\perp}}.
\end{equation}
Here, $\hat H_{\text{X-0}}$ is the free excitonic contribution and $\hat{H}_{\text{X-light}}$ the exciton-light interaction, cf. Ref. \cite{https://doi.org/10.1002/pssb.201800185}, and $\hat{H}_{B_{\parallel}}$ is the Hamiltonian that describes the interaction with an in-plane magnetic field, cf. Ref. \cite{snoeken2026theoryinplanemagneticfielddependentexcitonicspectra}. The interaction Hamiltonian with an out-of-plane magnetic field reads
\begin{equation}
    \hat H_{B_\perp} = \frac{1}{2} \mu_{\text{B}} B_\perp \sum_{\substack{\xi, s_1, s_2,  \nu}} g^{\xi, s_1, s_2}_\nu
\hat{P}^{\dagger}\vphantom{P}_{\nu}^{\xi,s_1,s_2}\hat P\vphantom{P}_{\nu}^{\xi, s_1, s_2},
\end{equation}
where $\mu_{\text{B}}$ is the Bohr magneton, $B_\perp$ the out-of-plane magnetic field strength and $ P^{\dagger}\vphantom{P}_{\nu}^{\xi,s_1,s_2}$ ($ \hat{P}\vphantom{\hat{P}}_{\nu}^{\xi,s_1,s_2}$) is the excitonic creation (annihilation) operator with excitonic quantum number $\nu$, valley $\xi$ and electron/hole spin $s_{1/2}$. $g^{\xi, s_1, s_2}_\nu$ is the excitonic g-factor, which encodes both the orbital and spin angular momentum contributions of the involved electron--hole pair \cite{deilmann2020ab}. The excitonic wavefunctions $\varphi_{\nu, \mathbf{q}}^{*\,\xi, s_1, s_2}$ with relative wave vector $\textbf{q}$ can be obtained by solving the Wannier equation \cite{mittenzwey2026coulombinteractionatomicallysemiconductors}. The excitonic Hamiltonian for the out-of-plane magnetic field is diagonal in the excitonic states and, thus, causes shifts of energy (Zeeman shifts). Critically, the g-factor of the spin-bright and spin-dark excitons differs, which enables us to tune them into energetic degeneracy.  
We note that the effect of the out-of-plane magnetic field can also be mimicked by strain, even though it is less controllable experimentally \cite{yagodkin2025fermi,kumar2024strain}. \\

In the following, we further restrict the excitonic Hamiltonian \cref{eq: Hamiltonian} onto the subspace that is spanned by the energetically lowest-lying spin-bright (\mbox{$b = \{K, \uparrow, \uparrow, 1s \}$}) and spin-dark excitons (\mbox{$d = \{K, \downarrow, \uparrow, 1s \}$}) and effectively includes dissipation $\hbar \gamma^{b/d}$ on operator-level, which results in an effective non-Hermitian theory. 
The non-Hermitian Hamiltonian acquires the following form: 
\begin{equation}
\label{eq: non-Hermitian two-level Hamiltonian}
    \hat{H} = \hat{H}_0 + \hat{H}_{\text{int}},
\end{equation}
where we distinguish 
between the intrinsic Hamiltonian
\begin{align}
\begin{split}
\label{eq: non-Hermitian two-level Hamiltonian intrinsic}
    \hat{H}_0 =&\, (\hbar \omega^b_{x, B_\perp} - i\hbar \gamma^b) \hat{P}^\dagger_b \hat{P}_b \\ &\, +  (\hbar \omega^d_{x, B_\perp} - i \hbar \gamma^d)\hat{P}^\dagger_d \hat{P}_d \\
&\, + \mathcal{B}_b  \hat{P}^\dagger_b \hat{P}_d + \mathcal{B}_b^*  \hat{P}^\dagger_d \hat{P}_b,
\end{split}
\end{align}
and the light--matter interaction Hamiltonian
\begin{align}
\label{eq: non-Hermitian two-level Hamiltonian interaction}
\hat{H}_{\text{int}} &= \hbar \Omega^b(t) \hat{P}^\dagger_b + \hbar (\Omega^b(t))^* \hat{P}_b.
\end{align}
The excitonic energies $\hbar \omega^{b/d}_{x, B_\perp}$ 
in \cref{eq: non-Hermitian two-level Hamiltonian intrinsic} 
are shifted due to the influence of the out-of-plane magnetic field $B_{\perp}$ and read:
\begin{equation}
\label{eq: excitonic shifted energy}
    \hbar \omega^{b/d}_{x,B_\perp} = \hbar \omega^{b/d}_x + \frac{1}{2} g^{b/d} \mu_{\text{B}} B_\perp,
\end{equation}
where $\hbar \omega_x^{b/d}$ refers to the magnetic-field-free excitonic energies.
The dissipation for the spin-bright and spin-dark state on the diagonals is given by
\begin{align}
    \hbar \gamma^{b/d}  = \hbar \gamma^{b/d}_{\text{non-rad}} + \hbar \gamma^{b/d}_{\text{rad}}.
    \label{eq:total_dephasing}
\end{align}
Here, the first contribution is the non-radiative dephasing $\hbar \gamma_{\text{non-rad}}^{b/d}$ and the second contribution is the radiative dephasing, which is given by 
\begin{align}
\label{eq: radiative dephasing bright}
\hbar \gamma_{\text{rad}}^{b} &= \frac{\omega_{}^{b}}{ 2\epsilon_0c_0 n_{\text{refr}}
}\left|\sum_\textbf{q} \varphi^b_{\textbf{q}} d^b\right|^2,
\\
\label{eq: radiative dephasing dark}
\hbar \gamma_{\text{rad}}^{d} &= 0,
\end{align}
with vacuum permittivity $\epsilon_0$, speed of light $c_0$, the dipole matrix element $d^b$ of the spin-bright transition and mean refractive index $n_{\text{refr}} = \frac{1}{2}(\sqrt{\epsilon_1} + \sqrt{\epsilon_2})$ of the homogeneous media surrounding the TMDC monolayer, originating from reradiation \cite{KNORR199627}. The radiative dephasing for the spin-dark exciton vanishes because the spin-dark transition dipole moment is zero. In \cref{eq: non-Hermitian two-level Hamiltonian intrinsic}, the off-diagonal coupling term is given by
\begin{equation}
 \mathcal{B}_{b} =  \frac{g_e}{2}\mu_{\text{B}} B_\parallel \sum_\textbf{q} \varphi_{ \mathbf{q}}^{b\, *} \varphi_{\textbf{q}}^{d},
\end{equation}
where $B_\parallel$ denotes the in-plane magnetic field strength, $g_e$ represents the free electronic g-factor that is roughly $g_e \approx 2$ \cite{PhysRevX.4.011034, Lu_2020, PhysRevB.102.115420}. In \cref{eq: non-Hermitian two-level Hamiltonian interaction}, the excitonic Rabi frequency is given by
\begin{align}
\label{eq: excitonic Rabi energy}
\begin{split}
   \Omega^{b}(t) = &\, \frac{1}{\hbar}\sum_{\textbf{q}} \varphi_{\textbf{q}}^{*\,b} d^{b}  E_0(t),
   \end{split}
\end{align}
where $E_0(t)$ is the incident electric field strength. Since we always stay in the regime of linear optics for weak electric fields, the light--matter Hamiltonian in \cref{eq: non-Hermitian two-level Hamiltonian interaction} is only needed to provide the coupling to the Maxwell field to calculate optical observables and we can therefore disregard its influence on the energetic landscape of the excitons given by \cref{eq: non-Hermitian two-level Hamiltonian intrinsic} and the resulting exceptional point. In the strong optical field regime \cite{mittenzwey2026excitonic,liu2015strong,RevModPhys.82.1489}, we would also have to take into account the energy renormalization due to the light field.

We note that the dephasing in \cref{eq: non-Hermitian two-level Hamiltonian intrinsic} (and \cref{eq:total_dephasing}) corresponds to the coherence decay and should not be confused with the recombination of incoherent occupations \cite{selig2018dark,brem2020phonon,thranhardt2000quantum}.
The non-radiative dephasing $\hbar \gamma^{b/d}_{\text{non-rad}}$ is computed by considering intravalley exciton--phonon interaction in a second-order Born--Markov approximation adhering to Refs.~\cite{Selig_2016,lengers2020theory,Schilp1994} with parameters from Refs.~\cite{Jin2014,Kormanyos_2015} at a temperature of $T=4\,$K as follows:
\begin{equation}
\label{eq: non-radiative dephasings}
    \hbar \gamma_{\text{non-rad}}^{b} \Big|_{T=4\,\text{K}} \approx \hbar \gamma_{\text{non-rad}}^{d} \Big|_{T=4\,\text{K}} = 0.16\,\text{meV}.
\end{equation}

\textit{Exceptional Points}–––The eigenvalues of the intrinsic Hamiltonian $\hat{H}_0$ in \cref{eq: non-Hermitian two-level Hamiltonian intrinsic} read:
\begin{align}
\label{eq: eigenvalue}
\begin{split}
    &\lambda^\mathcal{S} = \frac{1}{2}(\hbar \omega_{x, B_\perp}^b + \hbar \omega_{x, B_\perp}^d) - i\frac{1}{2}( \hbar \gamma^b + \hbar \gamma^d) \\
    & + \mathcal{S} \frac{1}{2} \sqrt{(\hbar \omega_{x, B_\perp}^b - \hbar \omega_{x, B_\perp}^d - i \hbar \gamma^b + i\hbar \gamma^d)^2 + 4 \mathcal{B}^2},
\end{split}    
\end{align}
with $\mathcal{B} \equiv |\mathcal{B}_b|$. We can decompose this expression into its real and imaginary components, yielding
\begin{equation}
\label{eq: eigenavalue decomposed}
    \lambda^\mathcal{S} = \hbar \omega ^\mathcal{S}_{x, B_\parallel, B_\perp} - i \hbar \gamma^\mathcal{S}_{B_\parallel, B_\perp},
\end{equation}
where $\hbar \omega ^\mathcal{S}_{x, B_\parallel, B_\perp}$ is the in-plane magnetic field dependent excitonic energy and $\hbar \gamma^\mathcal{S}_{B_\parallel, B_\perp}$ is the linewidth in the spin-hybrid basis denoted by the quantum number $\mathcal{S}$ according to  
Ref.~\cite{snoeken2026theoryinplanemagneticfielddependentexcitonicspectra}.

\begin{figure}[h]
    \centering
    \includegraphics[width=1\linewidth]{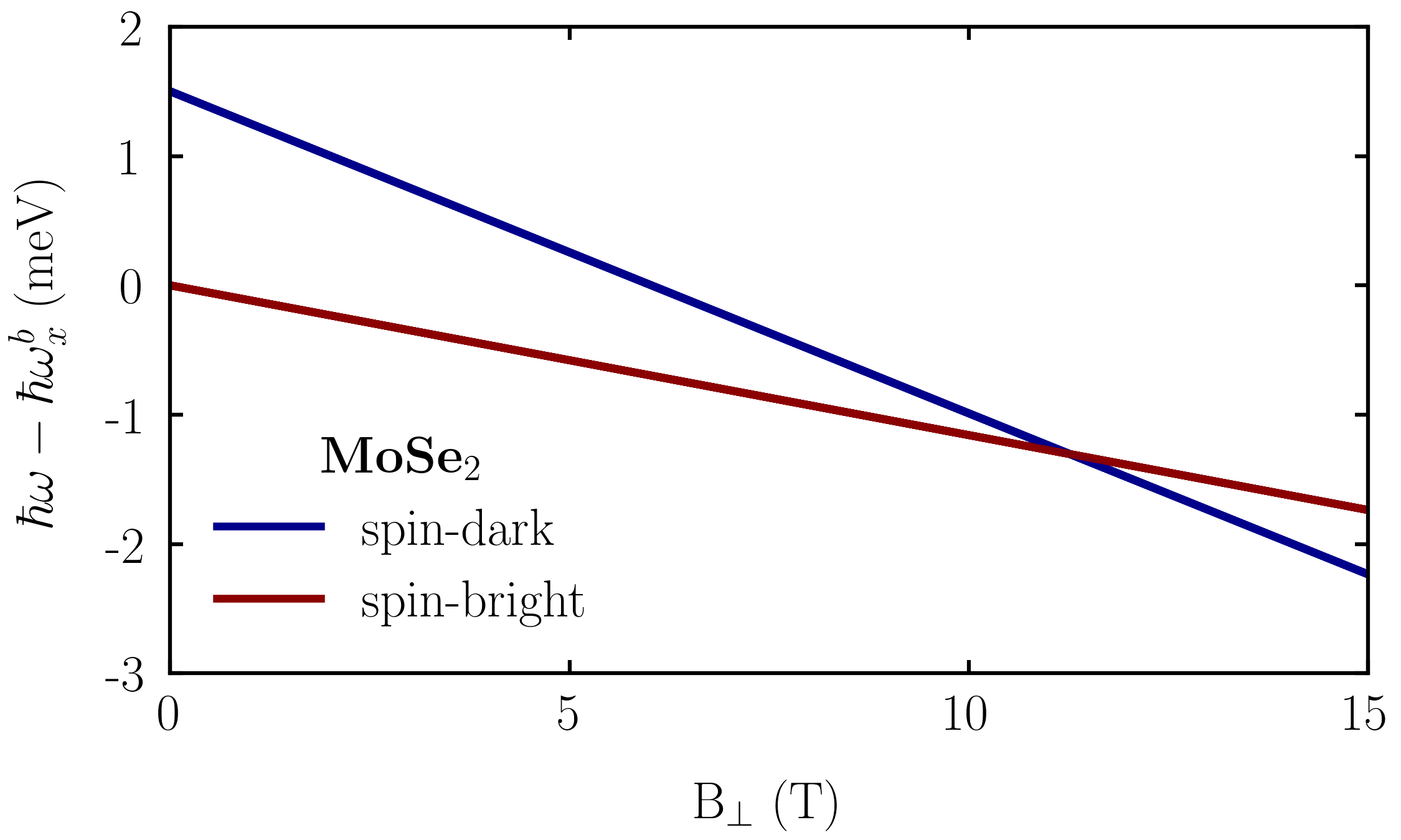}    \caption{The Zeeman shifts of spin-bright (red) and spin-dark exciton (blue) in a MoSe$_2$ monolayer under influence of an out-of-plane magnetic field.}
    \label{fig: Zeeman shifts}
\end{figure}

At first, to obtain an exceptional point, energetic degeneracy needs to be forced upon the system, i.e, we need to establish a regime where the spin-bright and spin-dark excitons exhibit equal energies. Since their g-factors are distinct, which originates from different fine structures of the respective excitons \cite{deilmann2020ab}, cf.\ \cref{tab: g-factors}, we obtain an energetic degeneracy by tuning the out-of-plane magnetic field to a strength of $B_\perp \approx 11$\,T, cf.\ \cref{fig: Zeeman shifts}. In other materials such as monolayer MoS$_2$, WS$_2$ or WSe$_2$, obtaining this degeneracy is not feasible, since it requires magnetic fields strengths exceeding 100\,T. 
\begin{table}[h]
    \centering
    \begin{tabular}{|c|c|c|}
    \hline
    Exciton & Measured g-factor & Source \\
    \hline
         Spin-bright (\textit{b}) & -4.0 & \cite{Robert_2020}  \\
        Spin-dark (\textit{d}) & -8.6 & \cite{Robert_2020} \\
    \hline
    \end{tabular}
    \caption{Experimentally measured g-factors for spin-bright and spin-dark excitons in a MoSe$_2$ monolayer.}
    \label{tab: g-factors}
\end{table}
At the point of degeneracy, the out-of-plane magnetic field $B_\perp  \equiv B_\perp^{\text{EP}}$ satisfies the condition:
\begin{equation}
\label{eq: condition out-of-plane}
      B_\perp^{\text{EP}} = \frac{2(\hbar \omega_x^d - \hbar \omega_x^b)}{\mu_{\text{B}}(g^b - g^d)}.
\end{equation} 
If we assume this condition to be fulfilled for the Hamiltonian in \cref{eq: non-Hermitian two-level Hamiltonian} by setting $B_\perp = B_\perp^{\text{EP}}$, the real part of \cref{eq: eigenavalue decomposed}, which corresponds to the excitonic energy, yields
\begin{align}
\label{eq: spin-hybridized energy (degenerate)}
\begin{split}
\hbar \omega_{x, B_\parallel, B_\perp}^{\mathcal S}
=
\begin{cases}
\hbar \omega_{\text{deg.}}, \quad &4\mathcal{B}^2 < \kappa^2, \\
  \hbar \omega_{\text{deg.}} + \mathcal{S} \frac{1}{2} \sqrt{ 4\mathcal{B}^2 - \kappa^2}, \quad &4\mathcal{B}^2 \geq \kappa^2,
\end{cases}
\end{split}
\end{align}
and the imaginary part of \cref{eq: eigenavalue decomposed}, which corresponds to the linewidth of the excitonic resonance, yields
\begin{align}
\begin{split}
\label{eq: spin-hybridized dephasing (degenerate)}
\hbar \gamma_{ B_\parallel, B_\perp}^{\mathcal S} &= 
\begin{cases}
\Gamma +\mathcal S \frac{\text{sgn}(\Phi)}{2}  \sqrt{ \kappa^2  - 4\mathcal{B}^2}, \quad &4 \mathcal{B}^2 < \kappa^2, \\
\Gamma, \quad &4 \mathcal{B}^2 \geq \kappa^2,
\end{cases}
\end{split}
\end{align}
where $\kappa = | \hbar \gamma^b - \hbar \gamma^d|$ is the linewidth difference of both excitonic states, $\hbar \omega_{\text{deg.}} \equiv \hbar \omega_{x, B_\perp^{\text{EP}}}^b = \hbar \omega_{x, B_\perp^{\text{EP}}}^d$ is the energy at which the excitons become energetically degenerate, $ \Gamma = \frac{1}{2}(\hbar \gamma^b + \hbar \gamma^d)$ is the mean value of the spin-bright and spin-dark linewidths and $\Phi = \gamma^b - \gamma^d $. From \cref{eq: spin-hybridized energy (degenerate)} and \cref{eq: spin-hybridized dephasing (degenerate)}, we define a weak coupling regime, where $4 \mathcal{B}^2 < \kappa^2$. Here, only a redistribution of linewidth occurs and the energies remain unaltered and degenerate. In contrast, we define the strong coupling regime for $4 \mathcal{B}^2 \geq \kappa^2$, where level repulsion is initialized, yet both linewidths remain equal. 
If $4 \mathcal{B}^2 = \kappa^2$, both linewidths and energies are degenerate.

The second crucial ingredient for obtaining exceptional points, apart from energetic degeneracy, is a coupling between the involved states. This is realized by the in-plane magnetic field $B_{\parallel}$ that hybridizes the spin-bright and spin-dark excitons. Under the condition of energetic degeneracy with $B_\perp  \equiv B_\perp^{\text{EP}}$, we obtain two degenerate eigenvalues in \cref{eq: spin-hybridized energy (degenerate),eq: spin-hybridized dephasing (degenerate)}, as soon as $4 \mathcal{B}^2 = \kappa^2$ holds.
The corresponding in-plane magnetic field strength $B_{\parallel}\equiv B_\parallel^{\text{EP}}$ reads:
\begin{equation}
\label{eq: exceptional point}
    B_\parallel^{\text{EP}} =  \beta \kappa \quad \text{with}  \quad \beta = \frac{1}{  | g_e \mu_{\text{B}}   \sum_\textbf{q} (\varphi^{b}_{\textbf{q}})^* \varphi_{\textbf{q}}^{d} |}.
\end{equation}

We note that the in-plane magnetic field, which is required to obtain the exceptional point $B_{\parallel}^{\text{EP}}$, scales linearly with the linewidth difference $\kappa$ with coefficient $\beta \approx 8.65 $\,T/meV. Therefore,  
if the linewidth difference $\kappa$ is experimentally managed to be kept sufficiently small, only moderate in-plane magnetic fields are required to generate an exceptional point. In the following, we use the computed parameters from previous work \cite{snoeken2026theoryinplanemagneticfielddependentexcitonicspectra}. \\

\begin{figure}[h]
    \begin{subfigure}{\linewidth}
        \centering
        \includegraphics[width=0.8\linewidth]{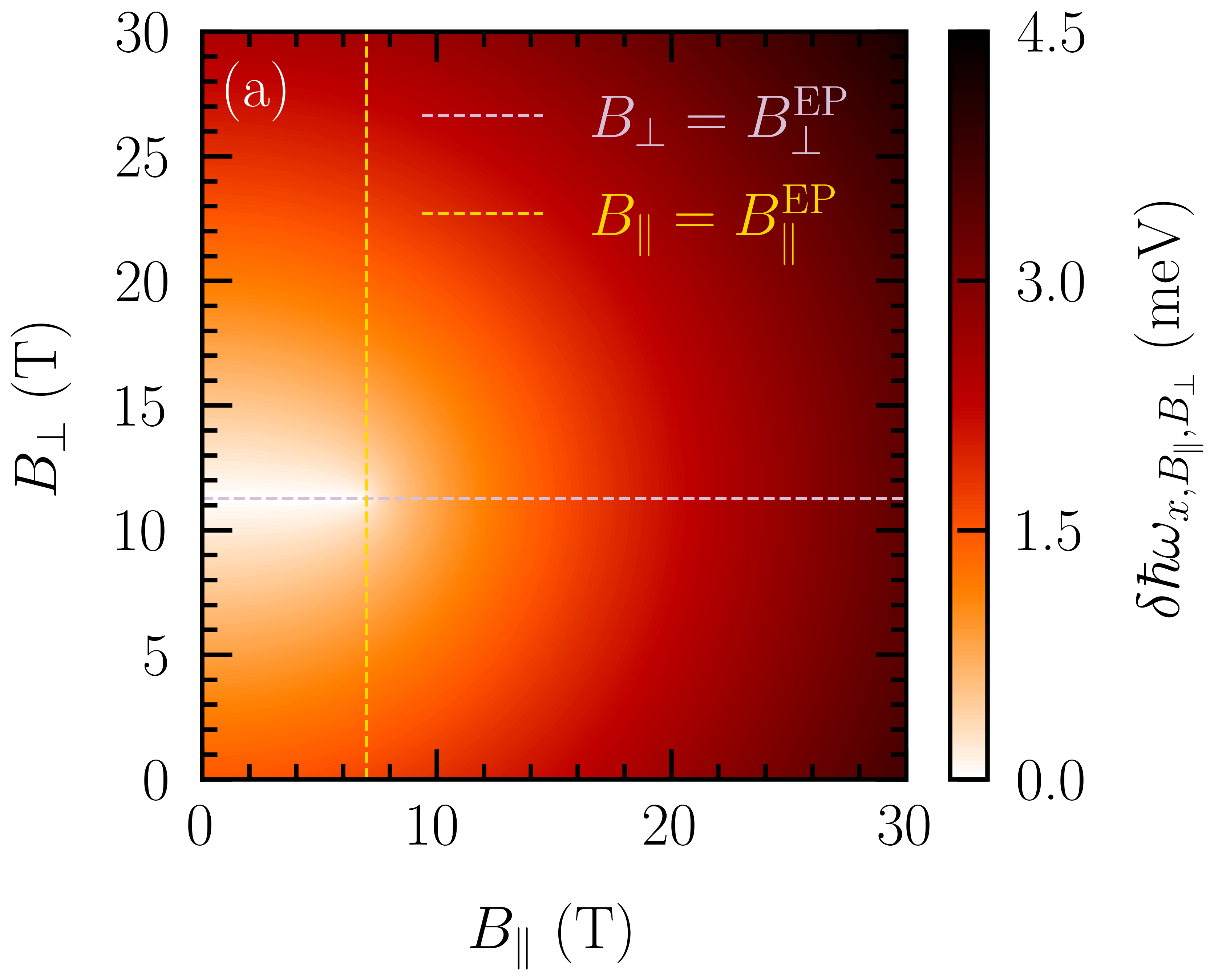}
    \label{fig: difference of spin-hybridized energies}
\end{subfigure}
    \begin{subfigure}{\linewidth}
        \centering
        \includegraphics[width=0.8\linewidth]{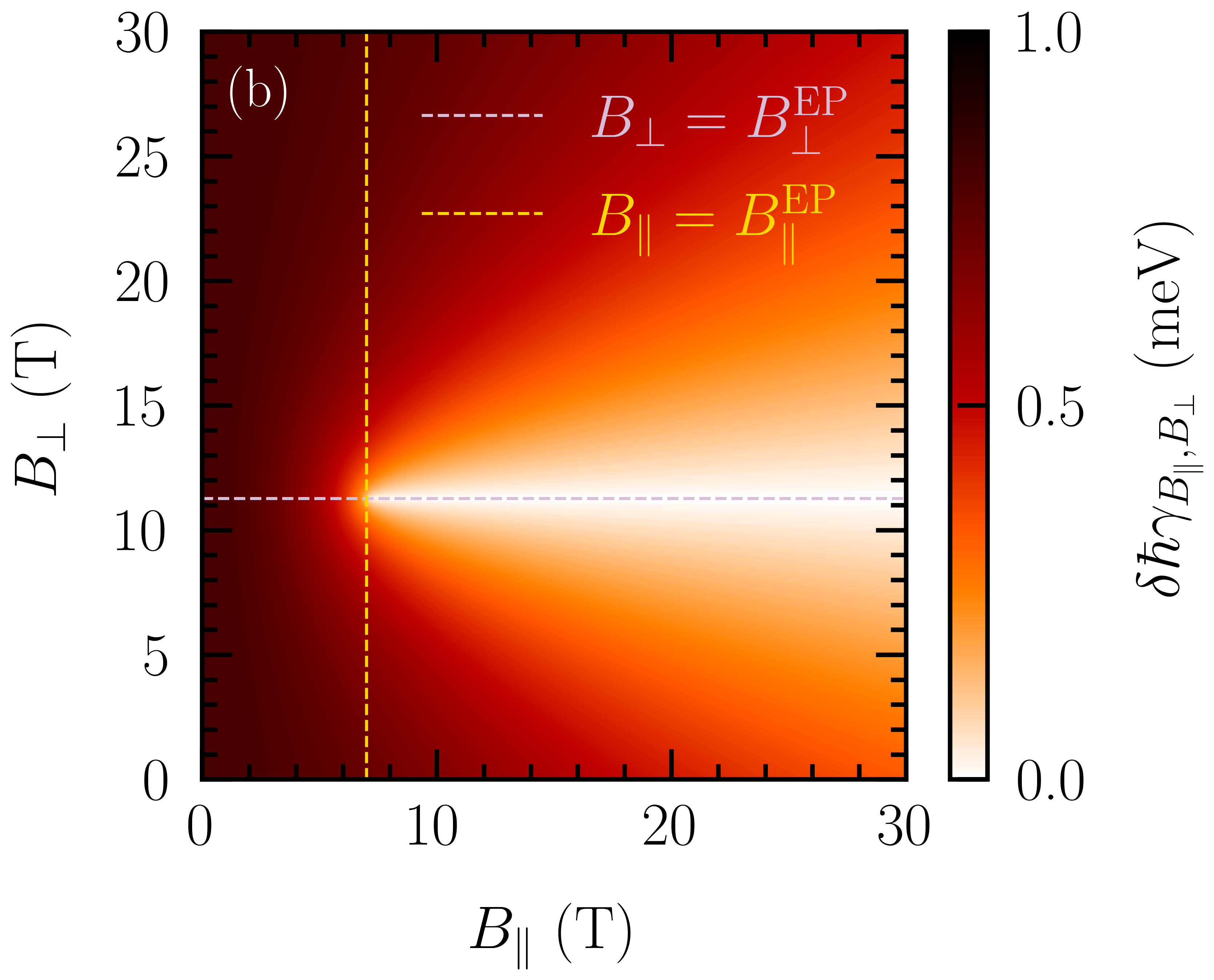}
        \label{fig: difference of spin-hybridized linewidths}
    \end{subfigure}
\caption{Magnetic field-dependent (a) difference of spin-hybridized energies  $\delta \hbar \omega_{x, B_\parallel, B_\perp}$ from \cref{eq: delta energy} and (b) difference of spin-hybridized linewidths $\delta \hbar \gamma_{B_\parallel, B_\perp}$ from \cref{eq: delta linewidth} with out-of-plane magnetic field strength $B_\perp$ on the y-axis and in-plane magnetic field strength $B_\parallel$ on the x-axis.}
\label{fig: contour energy and linewidth}
\end{figure}

To visualize the occurrence of the exceptional point, we depict the excitonic energy difference
\begin{align}
    \delta \hbar \omega_{x, B_\parallel, B_\perp} &= |\hbar \omega^{\mathcal{S}}_{x, B_\parallel, B_\perp} - \hbar \omega^{\overline{\mathcal{S}}}_{x,B_\parallel, B_\perp}|
    \label{eq: delta energy}
\end{align}
and the linewidth difference
\begin{align}
    \delta \hbar \gamma_{B_\parallel, B_\perp} &= |\hbar \gamma^{\mathcal{S}}_{B_\parallel, B_\perp} - \hbar \gamma^{\overline{\mathcal{S}}}_{B_\parallel, B_\perp}|
    \label{eq: delta linewidth}
\end{align}
over the two-dimensional parameter space $(B_\parallel, B_\perp)$ in \cref{fig: contour energy and linewidth}(a) and \cref{fig: contour energy and linewidth}(b), respectively. On the one hand, for an out-of-plane magnetic field strength $B_\perp = B_\perp^{\text{EP}}$, denoted by the purple dashed line, the spin-bright and spin-dark exciton become degenerate for in-plane magnetic fields, which are not too strong. On the other hand, the in-plane magnetic-field-strength $B_\parallel = B_\parallel^{\text{EP}}$ marks the transition from the weak coupling regime to the strong coupling regime, denoted by the yellow dashed line in \cref{fig: contour energy and linewidth}. In the weak coupling regime, only a redistribution of linewidth takes place, 
while the energies remain degenerate, whereas in the strong coupling regime, only level repulsion takes place and the linewidth difference remains constant. This behavior –– along the purple dashed line, where degeneracy is established –– is dictated by \cref{eq: spin-hybridized energy (degenerate)} and \cref{eq: spin-hybridized dephasing (degenerate)}. At the intersection of the yellow and purple dashed lines, the exceptional point occurs. Only directly at the exceptional point, the eigenstates coalesce and the energies (real parts of the complex eigenvalue from \cref{eq: eigenvalue}) and linewidths (imaginary parts of the complex eigenvalue from \cref{eq: eigenvalue}) become equivalent. If no degeneracy is established at out-of-plane magnetic fields $B_{\perp}\neq B_{\perp}^{\text{EP}}$, both level repulsion and linewidth redistribution take place and an abrupt regime change at $B_{\parallel} = B_{\parallel}^{\text{EP}}$ does not occur anymore.

We note that exceptional points originating from a square root as in \cref{eq: spin-hybridized energy (degenerate)} and \cref{eq: spin-hybridized dephasing (degenerate)} are excellent candidates for enhanced sensing and mode switching \cite{wang2019dynamics,doppler2016dynamically,ding2022non}. Moreover, at the degeneracy condition $B_\perp = B_\perp^\text{EP}$, the intrinsic non-Hermitian Hamiltonian can be written as a passive \(\mathcal{PT}\)-symmetric Hamiltonian (up to a global decay rate) \cite{roccati2022non,guo2009observation,wang2024non}. Subtracting the mean linewidth $\Gamma$ from the intrinsic Hamiltonian leads to an effective gain-loss description, where the linewidth difference provides the effective gain–-loss contrast. Thus, the transition from the weak coupling regime with linewidth redistribution and the strong coupling regime with level repulsion corresponds to the conventional broken-to-unbroken \(\mathcal{PT}\)-symmetric transition \cite{bender2024PT,alase2022operational,mostafazadeh2010pseudo,mostafazadeh2003exact,bender1998real}.

\begin{figure}[h]
    \centering
    \includegraphics[width=0.8\linewidth]{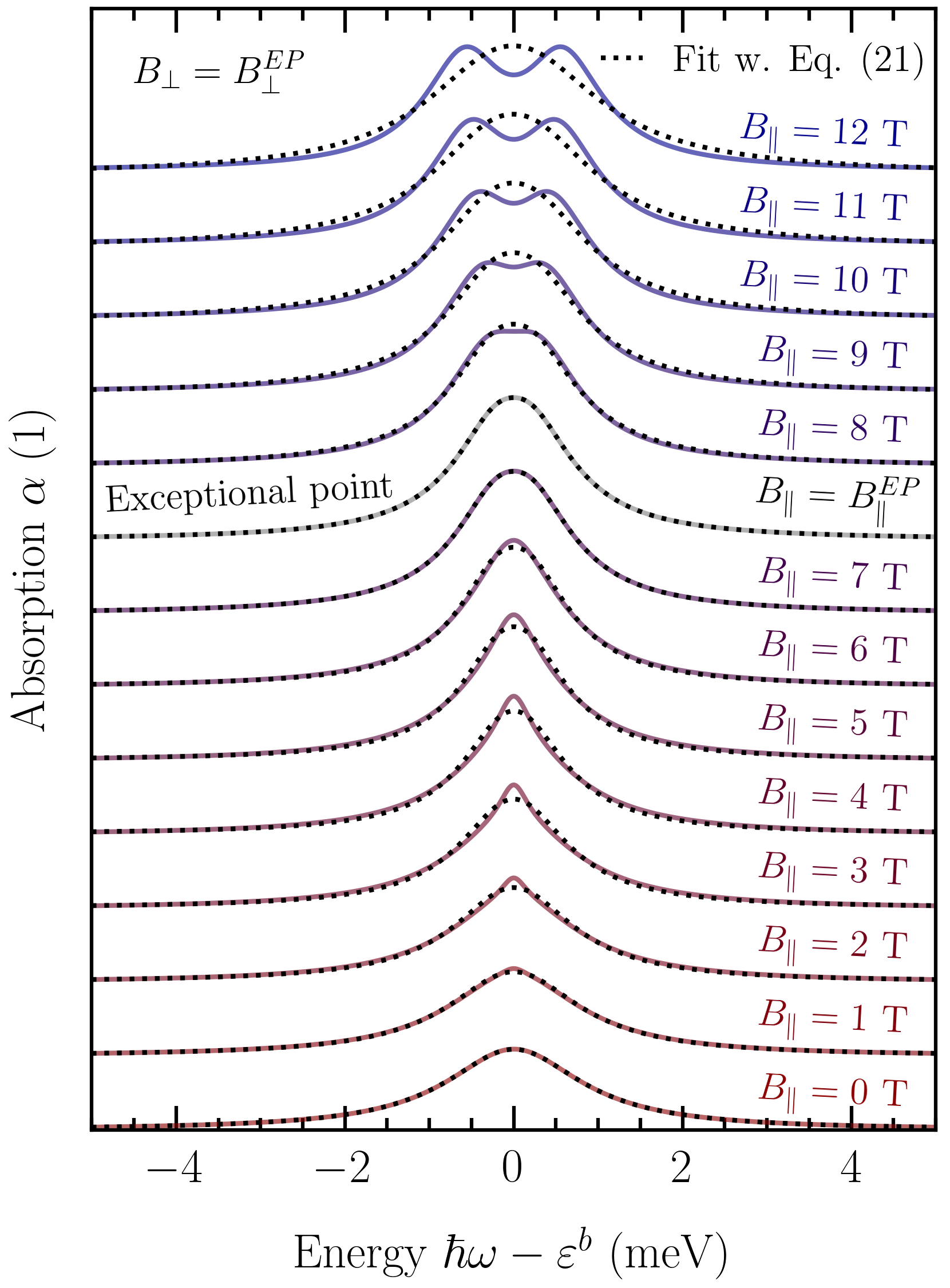}
    \caption{Linear absorption spectrum $\alpha(\omega)$ under increasing in-plane magnetic field-strength with out-of-plane field-strength $B_\perp = B_\perp^{\text{EP}}$. All spectra are fitted with \cref{eq: fit}.}
    \label{fig: linear absorption spectrum}
\end{figure}

\textit{Linear Absorption Spectrum}–––In \cref{fig: linear absorption spectrum}, we depict the linear absorption spectrum $\alpha(\omega)$ (cf.\ the Supplementary Material (SM) for details) of a MoSe$_2$ monolayer encapsulated in h-BN for increasing in-plane magnetic field strengths $B_{\parallel}$ at a degeneracy-enforcing out-of-plane magnetic field of $B_{\perp} = B_{\perp}^{\text{EP}}$ (cf.\ the purple dashed line in \cref{fig: contour energy and linewidth}) using the parameters from Ref.~\cite{snoeken2026theoryinplanemagneticfielddependentexcitonicspectra}. The dotted lines in \cref{fig: linear absorption spectrum} denote a fit by using the spectral function
\begin{equation}
\label{eq: fit}
    \alpha_{\text{fit}}(\omega) = \theta_1 \mathcal{L}(\hbar \omega) + \theta_2 \mathcal{L}^2(\hbar \omega)
\end{equation} 
with
\begin{equation}
    \mathcal{L}(\hbar \omega) = \frac{1}{(\hbar \omega - \varepsilon)^2 + \gamma^2},
\end{equation}
and fitting parameters $\theta_1, \theta_2, \gamma, \varepsilon \in \mathbb{R}$. 
\cref{eq: fit} has been deduced from our self-consistently derived absorption spectrum $\alpha(\omega)$ (details in the SM) and describes the spectral profile directly at the exceptional point. Its shape, the sum of a Lorentzian and Lorentzian squared, is consistent with the lineshape at second order exceptional points derived in Refs.~\cite{ren2021quasinormal,khanbekyan2020decay,hashemi2022linear,pick2017general}. To force the fit function onto a single-peak structure, we have to formulate bounds for the fitting parameters, cf.\ the SM for details.

\begin{figure}[h]
    \centering
    \includegraphics[width=0.9\linewidth]{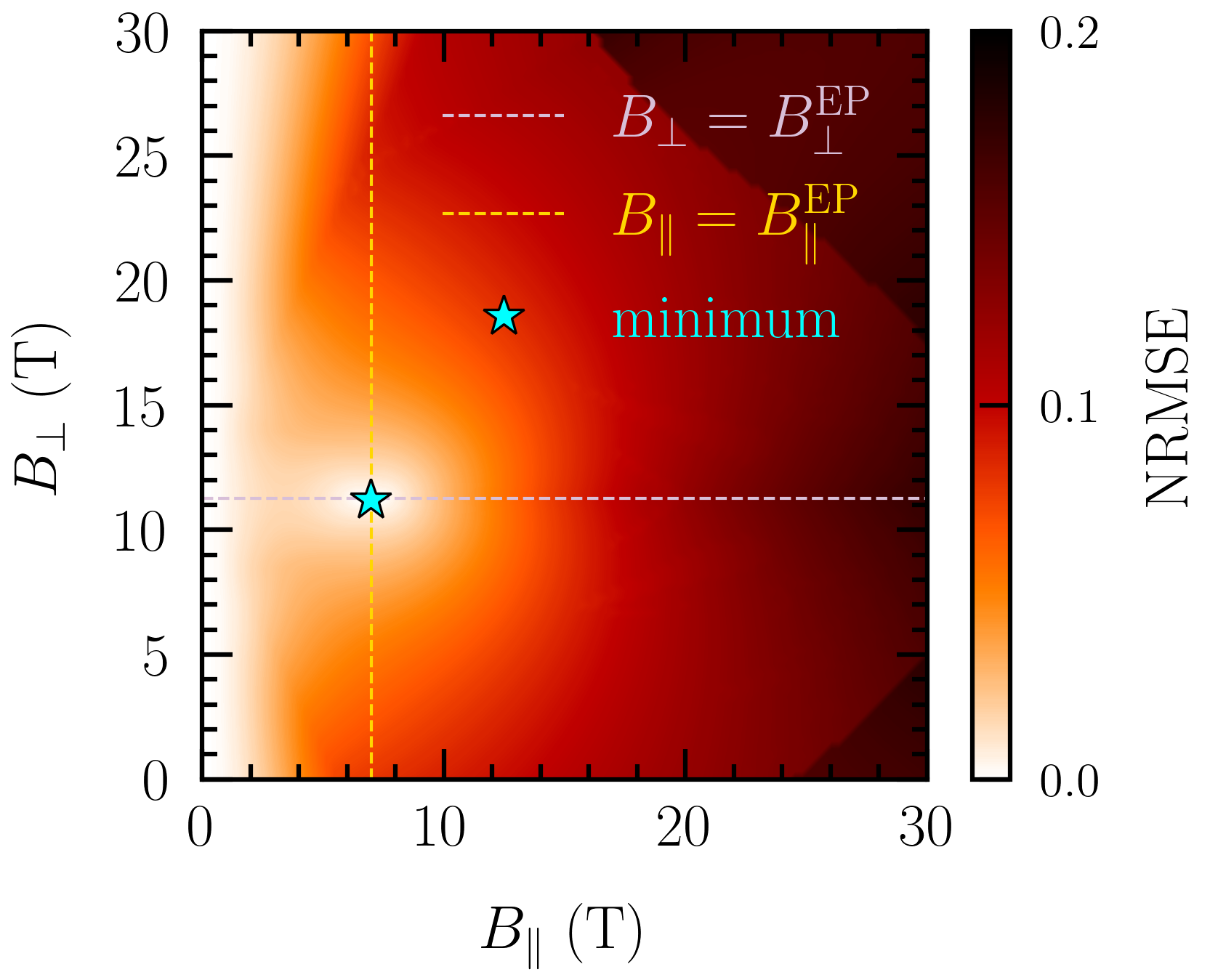}
    \caption{Magnetic-field dependent NRMSE of the linear absorption spectrum $\alpha(\omega)$ w.r.t.\ the fit function from \cref{eq: fit} with out-of-plane magnetic field $B_\perp$ on the y-axis and in-plane magnetic field $B_\parallel$ on the x-axis.}
    \label{fig: NRMSE}
\end{figure}

In the linear absorption spectrum in \cref{fig: linear absorption spectrum}, starting from a single Lorentzian fully described by the fit function from \cref{eq: fit} at zero in-plane magnetic fields $B_{\parallel} = 0\,$T, 
at small nonzero in-plane magnetic fields of $B_\parallel = 1$\,T, a ``hump'' appears midst the original peak. This originates from the former spin-dark exciton, which initially exhibits a much smaller linewidth compared to the spin-bright exciton within our assumptions of disorder-free samples at 4\,K, cf.\ \cref{eq: non-radiative dephasings}. Hence, at small nonzero in-plane magnetic fields, the spectrum cannot be fully described by a single Lorentzian anymore, nor as a superposition of two Lorentzians and also the fit function from \cref{eq: fit} deviates. 
At increasing but small in-plane magnetic field strengths ($B_{\parallel}<B_{\parallel}^{\text{EP}}$), the former spin-dark exciton further obtains oscillator strength and linewidth from the spin-bright exciton, until both resonances reach equivalence at the exceptional point $B_\parallel = B_\parallel^{\text{EP}}$. 
At this point, the fit function from \cref{eq: fit} describes the spectrum without deviation again. 
Upon increasing the in-plane magnetic field further, the already discussed level repulsion and strong-coupling regime are initiated, which drives the fit function from \cref{eq: fit} away from the spectrum. 
To describe this quantitatively, we define a normalized root mean square error NRMSE of a given spectrum $\alpha(\omega)$ with respect to the spectral profile $\alpha_{\text{fit}}(\omega)$ from \cref{eq: fit}:
\begin{align}
\label{eq:NRMSE}
    \text{NRMSE}(B_{\perp},B_{\parallel}) = \frac{1}{\mathcal{N}} \sqrt{ \int \text{d} \omega \frac{|\alpha(\omega)-\alpha_{\text{fit}}(\omega)|^2}{\omega_{\text{max}} - \omega_{\text{min}}}}
\end{align}
where $\mathcal{N}$ is a normalization constant, given by the maximum absorption within the considered spectral and magnetic-field range, and the integral runs over the domain of numerical evaluation. The NRMSE is depicted in \cref{fig: NRMSE} over the two-dimensional parameter space $(B_{\perp},B_{\parallel})$ and we obtain a suitable metric for the proximity to an exceptional point that is experimentally accessible: At the exceptional point, the NRMSE acquires a local minimum and becomes zero. 
In real-world samples, next to homogeneous broadening described by $\hbar\gamma^{b/d}$, cf.\ \cref{eq:total_dephasing}, inhomogeneous broadening always influences the spectral profile to some degree. 
We have verified that the NRMSE still acquires a local minimum, if we take into account the effect of static disorder, as long as the induced inhomogeneous broadening does not exceed 0.3 meV (half width at half maximum) at $B_\parallel= 0$\, T. Otherwise, the minimum of the NRMSE vanishes and the exceptional point becomes unidentifiable, cf.\ the corresponding discussion in the SM. Nevertheless, such a regime of weak disorder has been already achieved experimentally \cite{shree2018observation,cadiz2017excitonic,ajayi2017approaching}. Therefore, using the NRMSE in absorption measurements under externally applied in-plane magnetic fields in 
MoSe$_2$ monolayers at cryogenic temperatures of approximately 4\,K can be a viable detection method for an exceptional point. We suspect that in other experiments like photoluminescence, the exceptional point manifests in a similar fashion.

\textit{Conclusion}---By deriving an effective Hamiltonian, we showed 
how to generate an exceptional point involving the energetically lowest spin-bright and spin-dark exciton in monolayer MoSe$_2$ by using strong and tilted magnetic fields. After establishing degeneracy with the out-of-plane magnetic field, the exceptional point marks the transition from the weak coupling regime with respect to the in-plane magnetic field with linewidth redistribution to the strong coupling regime with level repulsion. 
By using a suitable magnetic-field-dependent metric, which captures the deviation of the actual absorption lineshape to the exact lineshape directly at the exceptional point, we are able to formulate the fingerprint of the exceptional point in terms of measurable quantities, paving the way for its experimental detection.

\textit{Data availability statement}---The data that support the findings of this article are not publicly available. The data are available from the authors upon reasonable request.

\textit{Acknowledgments}---We would like to thank R.~Lemke (Technische Universität Berlin) wholeheartedly for many helpful discussions and critical feedback throughout the project. We thank C.~Gatsios, C.~Gahl, M.~Weinelt (Freie Universität Berlin) and Y.~Joglekar (Portland State University) for reflecting on the ideas of this project with us and we thank R.~Binder (University of Arizona) for supporting this project. The authors also acknowledge the DFG within the CRC 1772 mol2Dmat project (project number A03; project ID 555467911). H.M.\ acknowledges funding by project 21209528 (``proof of trust''). We acknowledge the assistance of generative AI (ChatGPT and Claude) for data analysis, brainstorming and coding.

\bibliography{bib}

\onecolumngrid
\newpage

\appendix

\appendix
\section{Linear Absorption Spectrum}
\label{app: Linear Absorpion Spectrum}
To model the linear absorption spectrum, we adapted the expression from Ref.~\cite{snoeken2026theoryinplanemagneticfielddependentexcitonicspectra}, which, due to using partial fraction decomposition, diverges at the exceptional point, and assumes that the resonances are sufficiently separated, which does not hold in our degenerate case. The solution of the equation of motion –– in accordance with Eq. (10) from Ref. \cite{snoeken2026theoryinplanemagneticfielddependentexcitonicspectra} before partial fraction decomposition is applied –– for the spin-bright and spin-dark excitons that are coupled through the in-plane magnetic field reads
\begin{align}
\label{eq: solution frequency}
        P^{b}(\omega) &= \frac{\hbar\Omega^b(\omega) \big(  \hbar \omega_{x, B_\perp}^d - \hbar \omega  - i \hbar \gamma^{d} \big)}{(\hbar \omega - \hbar \omega_{x, B_\perp, B_\parallel}^{\mathcal{S}=1} + i \hbar \gamma^{\mathcal{S}=1})(\hbar \omega - \hbar \omega_{x, B_\perp, B_\parallel}^{\mathcal{S}=-1} + i \hbar \gamma^{\mathcal{S}=-1})   }
\end{align}
The linear absorption spectrum can be calculated as \cite{bookKnorr,Katsch_2020}
\begin{equation}
\label{eq: absorption general}
    \alpha = 1 - T(\omega) - R(\omega)
\end{equation}
with
\begin{align}
\label{eq: transmission general}
T(\omega) = 
\left|1 + \frac{i\hbar\gamma_{\text{rad}}^{b}( \hbar\omega_{x,B_\perp}^{d} - \hbar\omega -  i\hbar\gamma^{d})}
{(\hbar \omega - \hbar \omega_{x, B_\perp, B_\parallel}^{\mathcal{S}=1} + i \hbar \gamma^{\mathcal{S}=1})(\hbar \omega - \hbar \omega_{x, B_\perp, B_\parallel}^{\mathcal{S}=-1} + i \hbar \gamma^{\mathcal{S}=-1})}
\right|^2
\end{align}
and
\begin{align}
\label{eq: reflection general}
R(\omega) = 
\left| \frac{i\hbar\gamma_{\text{rad}}^{b}(  \hbar\omega_{x,B_\perp}^{d} - \hbar\omega -i\hbar\gamma^{d})}
{(\hbar \omega - \hbar \omega_{x, B_\perp, B_\parallel}^{\mathcal{S}=1} + i \hbar \gamma^{\mathcal{S}=1})(\hbar \omega - \hbar \omega_{x, B_\perp, B_\parallel}^{\mathcal{S}=-1} + i \hbar \gamma^{\mathcal{S}=-1})}
\right|^2.
\end{align}
At the exceptional point, it holds accordingly to \cref{eq: spin-hybridized energy (degenerate)} and \cref{eq: spin-hybridized dephasing (degenerate)} that
\begin{equation}
    \hbar \omega_{\text{deg.}} =\hbar\omega_{x,B_\perp^{\text{EP}},B_\parallel^{\text{EP}}}^{\mathcal{S}=1} =  \hbar\omega_{x,B_\perp^{\text{EP}},B_\parallel^{\text{EP}}}^{\mathcal{S}=-1} \qquad \text{and} \qquad \Gamma = \hbar \gamma_{B_\parallel^{\text{EP}}}^{\mathcal{S} = 1} = \hbar \gamma_{B_\parallel^{\text{EP}}}^{\mathcal{S} = -1} .
\end{equation}
Plugging this in to \cref{eq: absorption general}, the linear absorption spectrum simplifies to
\begin{align}
\label{eq: transmission general}
T(\omega) = 
\left|1 + \frac{i\hbar\gamma^b_{\text{rad}}( \hbar\omega_{\text{deg.}} - \hbar\omega -  i\hbar\gamma^{d})}
{(\hbar \omega - \hbar \omega_{\text{deg.}}  + i \Gamma)^2 } \right|^2 \qquad \text{and} \qquad R(\omega) = 
\left| \frac{i\hbar\gamma^b_{\text{rad}}(\hbar\omega_{\text{deg.}} - \hbar\omega  -  i\hbar\gamma^{d})}
{(\hbar \omega - \hbar \omega_{\text{deg.}}  + i \Gamma)^2 }
\right|^2
\end{align}
respectively. The simplified expression for the absorption spectrum is used to identify the lineshape at the exceptional point, namely
\begin{equation}
    \alpha(\omega) = \frac{A}{(\hbar \omega - \hbar \omega_{\text{deg.}})^2 + \Gamma^2} +\frac{B}{\left[ (\hbar \omega - \hbar \omega_{\text{deg.}})^2 + \Gamma^2 \right]^2 } 
\end{equation}
with
\begin{align}
    A &= 2\hbar\gamma^b_{\text{rad}} \left( 2\Gamma - \hbar\gamma^{d} - \hbar\gamma^b_{\text{rad}} \right), \qquad
    B = 2\hbar\gamma^b_{\text{rad}} \left( \Gamma - \hbar\gamma^{d} \right) \left[ \hbar\gamma^b_{\text{rad}} \left( \Gamma + \hbar\gamma^{d} \right) - 2\Gamma^2 \right].
\end{align}
which is the addition of a squared-Lorentzian and a single Lorentzian. This function can be used to fit the spectra in \cref{fig: linear absorption spectrum} and \cref{fig: NRMSE}. The fit function is depicted in \cref{eq: fit}. We have to be careful because the lineshape is capable of describing spectra with two peaks, which would corrupt the detection of the exceptional point because the NRMSE can try to adapt to the level-repulsed spectra in the unbroken regime. To prevent this, we restrict the fit to the regime where the derivative of \cref{eq: fit} vanishes only at $\hbar\omega = \varepsilon$. This condition takes a simple form if we write the fit as
\begin{equation}
  \alpha(\omega) = \frac{a}{d} + b \,\frac{a\gamma^2}{d^2}, \qquad
  d = (\hbar\omega-\varepsilon)^2+\gamma^2 ,
\end{equation}
for which the condition reduces $b\geq -1/2$. Restricting the fit to this region excludes double-peaked regimes, which are not relevant for identifying the minimum of the NRMSE, and in practice leads to a more reliable convergence of the fit. This condition is automatically satisfied upon computing the absorption spectrum microscopically.
\section{Static Disorder}
\label{app: Static Disorder}
To account for inhomogeneous broadening, we assume that the excitonic energies are subjected to static disorder, i.e.
\begin{equation}
    \hbar \omega^{b/d}_{x, B_\perp,n} = \hbar \omega^{b/d}_{x, B_\perp} + \delta_n,
\end{equation}
where we labeled the excitonic energies with an additional quantum number $n$ that represent a subensemble of the excitons, whose energies are shifted by the energy $\delta_n$ due to environmental degrees of freedom with an underlying Gaussian distribution $p(\delta_n)$, i.e.
\begin{equation}
\label{eq: disorder distribution}
    p(\delta_n) = \frac{1}{\sqrt{\pi}\,\delta_0} e^{- \delta_n^2/\delta^2_0},
\end{equation}
where $\frac{\delta_0}{\sqrt{2}}$ determines the standard deviation.  
In the following, we assume that the spin-bright and spin-dark excitons are subjected to an equivalent shift, since both originate from the same local environment, leading to the excitonic polarization from \cref{eq: solution frequency} that is altered as follows upon inclusion of the randomized shifts $\delta_n$:
\begin{align}
\label{eq: solution frequency disorder}
        P^{b}_n(\omega) &= \frac{\hbar\Omega^b(\omega) \big( \hbar \omega_{x, B_\perp}^d + \delta_n - \hbar \omega  - i \hbar \gamma^{d} \big)}{(\hbar \omega - \hbar \omega_{x, B_\perp, B_\parallel}^{\mathcal{S}=1} - \delta_n + i \hbar \gamma^{\mathcal{S}=1})(\hbar \omega - \hbar \omega_{x, B_\perp, B_\parallel}^{\mathcal{S}=-1} - \delta_n + i \hbar \gamma^{\mathcal{S}=-1})   }.
\end{align}
We eliminate the quantum number $n$ by an averaging procedure, i.e.
\begin{equation}
\label{eq: disorder average}
    P^{b}(\omega) = \textbf{}\sum_n p(\delta_n)\, \Delta\delta \, P^{b}_n(\omega).
\end{equation}
This implies that we make the assumption that the transition dipole matrix element $d^b$ is independent of $n$. 
Here, $\Delta\delta$ denotes the spacing between neighboring energy shifts $\delta_n$, chosen such that the numerical evaluation converges. 
\begin{figure}[h]
    \centering
    \begin{subfigure}{0.48\linewidth}
        \centering
        \includegraphics[width=\linewidth]{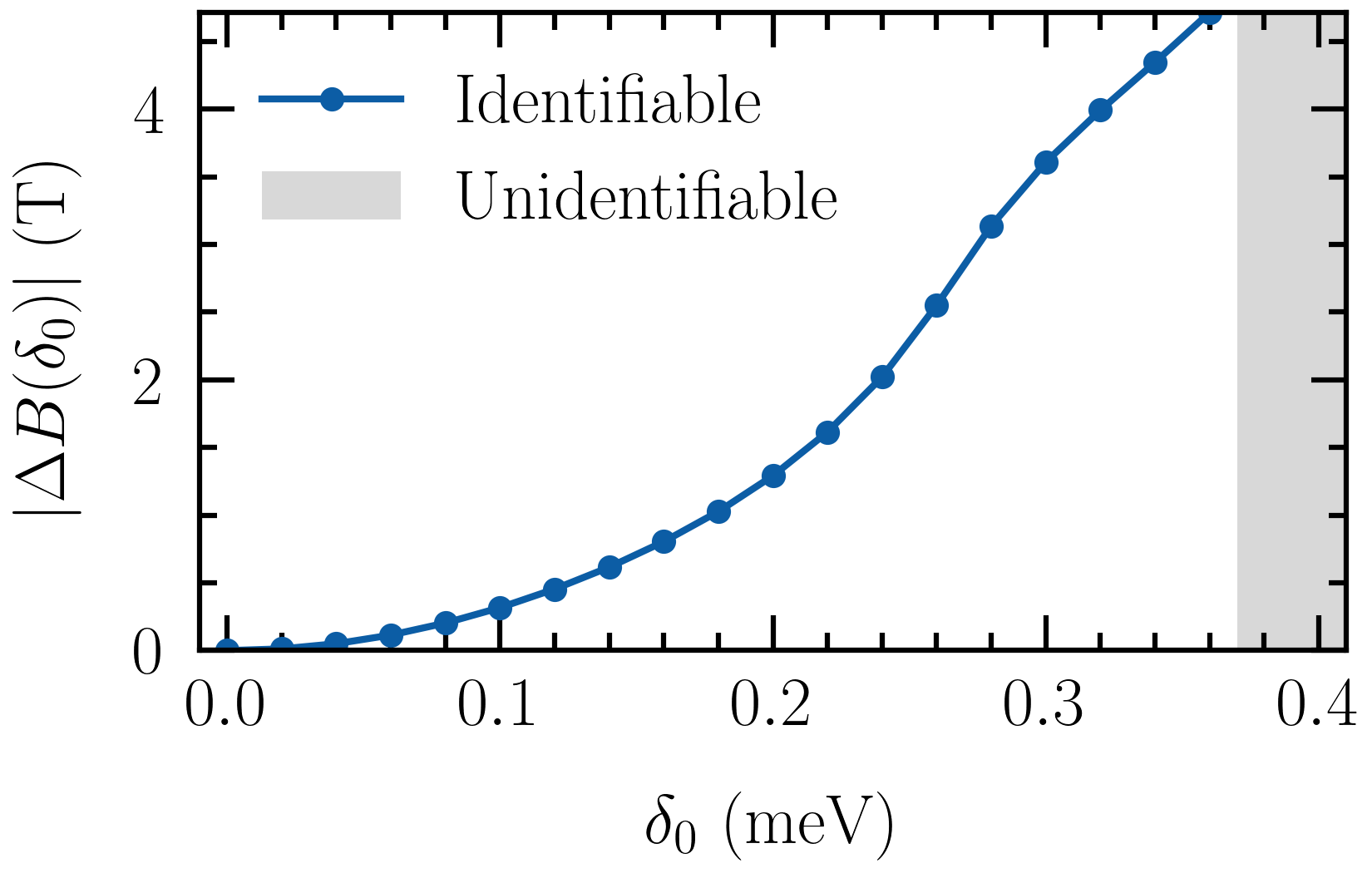}
        \label{fig:disorder_a}
    \end{subfigure}
    \hfill
    \begin{subfigure}{0.48\linewidth}
        \centering
        \includegraphics[width=0.82\linewidth]{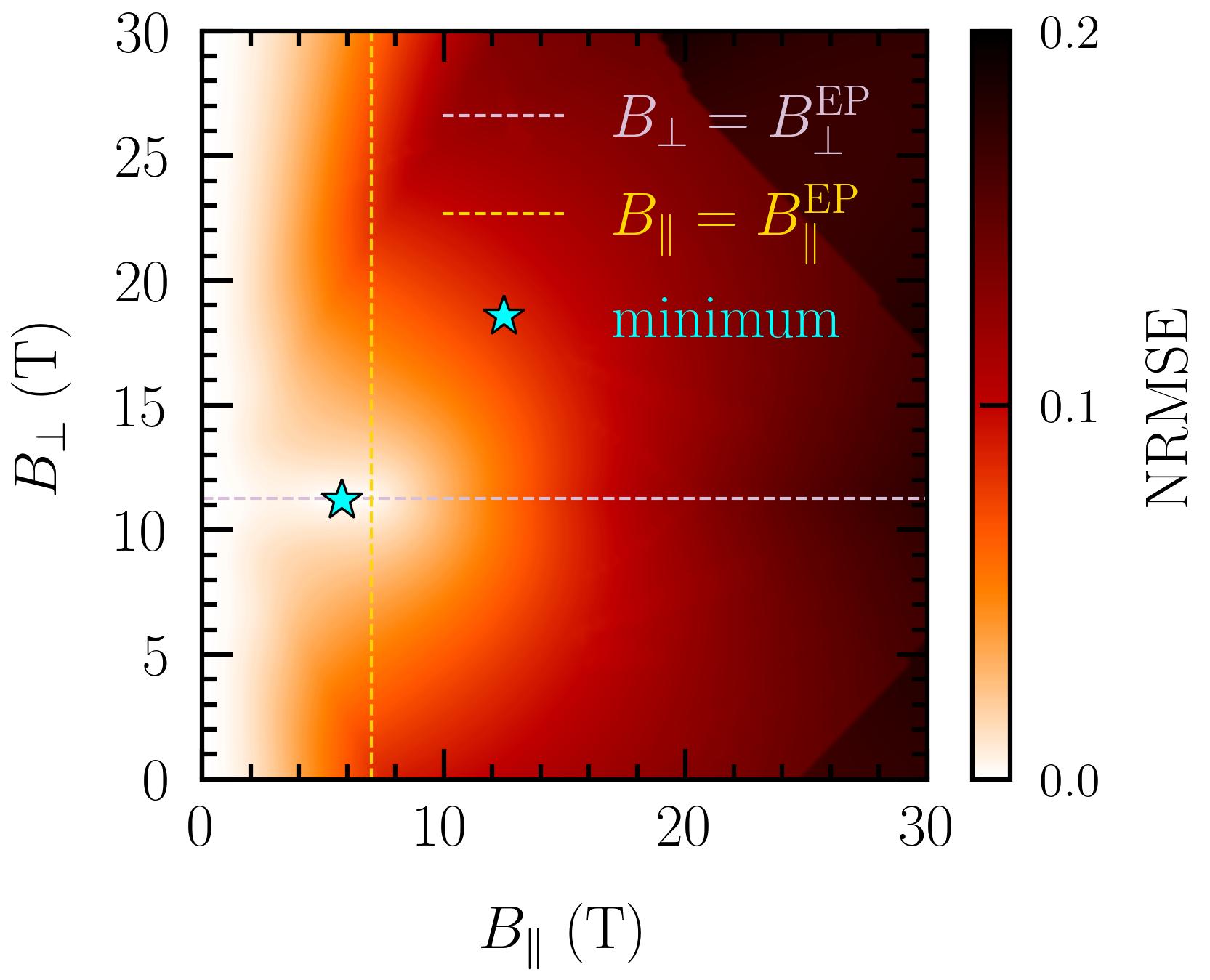}
        \label{fig:disorder_b}
    \end{subfigure}
    \caption{(a) Distance of the exceptional point $\Delta B(\delta_0)$ from \cref{eq: distance exceptional point} to the disorder-free exceptional point as a function of disorder, (b) same as \cref{fig: NRMSE} from the main manuscript but with disorder $\delta_0 = 0.2 \text{meV}$.}
    \label{fig:disorder}
\end{figure}
In \cref{fig:disorder}, we depict the distance $\Delta B(\delta_0)$ of the exceptional point (in terms of magnetic fields) of a disordered sample to the disorder-free sample over the deviation $\delta_0$, i.e.
\begin{equation}
\label{eq: distance exceptional point}
\Delta B(\delta_0) = |B^{\text{min}}(\delta_0) - (B_\perp^{\text{EP}}, B_\parallel^{\text{EP}}) |
\end{equation}
where $B^{\text{min}}(\delta_0)$ is the numerically extracted minimum of the NRMSE from \cref{eq:NRMSE} with a spectrum that is computed with \cref{eq: solution frequency disorder}. \cref{fig:disorder}(a) demonstrates that the exceptional point is shifted upon including disorder. Nevertheless, the NRMSE assumes a minimum and the signature of the exceptional point is intact, as long as the disorder is weak. Upon increasing the disorder beyond $\delta_0 \approx 0.36$\,meV (corresponding to a HWHM of $\approx 0.3$\,meV), the NRMSE loses this character and the exceptional point becomes unidentifiable. In \cref{fig:disorder}(b), we depict the NRMSE as a function of the magnetic field-tuple $(B_\perp, B_\parallel)$ according to \cref{fig: NRMSE} with an example static disorder of $\delta_0 = 0.2$\,meV (corresponding to an inhomogeneous HWHM of 0.17\,meV) and observe that it still assumes a minimum.

\end{document}